\documentclass[aps,prx,reprint,superscriptaddress,nofootinbib]{revtex4-2}
\usepackage{graphicx} 

\usepackage[margin=1in]{geometry}
\usepackage{amsmath,amssymb}
\usepackage{graphicx}
\usepackage{booktabs}
\usepackage[T1,OT1]{fontenc}        
\DeclareTextSymbolDefault{\DJ}{T1}  
\usepackage{xcolor}
\usepackage{comment}
\usepackage[colorlinks=true,allcolors=blue]{hyperref}

\begin{document}
\title{The Kagome Heisenberg Antiferromagnet May Be a Gapped Spin Liquid: Evidence from Memory-Efficient Parallelized Tensor-Network Calculations}

\author{Arpit Arora}
\email{ararora@nvidia.com}
\affiliation{NVIDIA, Santa Clara, California 95051, USA}

\author{Paavai Pari}
\affiliation{NVIDIA, Santa Clara, California 95051, USA}

\author{Addison D. S. Richards}
\affiliation{NVIDIA, Santa Clara, California 95051, USA}

\author{Paul Springer}
\affiliation{NVIDIA, Santa Clara, California 95051, USA}

\author{Daniel Lowell}
\affiliation{NVIDIA, Santa Clara, California 95051, USA}

\author{Prineha Narang}
\affiliation{Division of Physical Sciences, College of Letters and Science, University of California, Los Angeles (UCLA), Los Angeles, CA, USA}
\affiliation{Department of Electrical and Computer Engineering, UCLA, Los Angeles, CA, USA}

\author{Brucek Khailany}
\affiliation{NVIDIA, Santa Clara, California 95051, USA}

\author{Taylor L. Patti}
\email{tpatti@nvidia.com}
\affiliation{NVIDIA, Santa Clara, California 95051, USA}

\begin{abstract}
\noindent
Whether the ground state of spin-$1/2$ kagome Heisenberg antiferromagnet is a gapped $\mathbb{Z}_2$ or a gapless U(1) Dirac spin liquid is both an open question for condensed matter physics and a touchstone problem for quantum simulation. While two-dimensional tensor networks, such as infinite projected entangled-pair states (iPEPS), can simulate these systems without imposed symmetries or finite-size bias, optimizing iPEPS 
with their full environment has proven too memory-intensive beyond small, and thus often overly approximate, bond dimensions $D$. We remove this memory bottleneck by slicing the dominant corner-transfer-matrix and full-update contractions, and then computing the slices across multiple GPU nodes without introducing added approximation. We benchmark our simulations up to $D=24$, achieving a ${\sim}1000$-fold memory reduction and $115\times$ speedup over traditional iPEPS calculations. Using our efficient simulations and up to 64 NVIDIA GB200 GPUs, we perform the largest full-update iPEPS kagome Heisenberg antiferromagnet simulations ($D=22$) achieved to-date, a dramatic improvement over previous techniques that were limited to $D \leq 6$. Remarkably, simulations in this extended range of $D$ capture a reorganization of the state at $D\approx10$, transitioning from a $120^\circ$ Néel order to a quantum spin liquid with no valence-bond order. At $D\ge20$, we find that the correlation length nearly saturates. Based on these signatures, we conclude that the kagome Heisenberg antiferromagnet ground state is a gapped $\mathbb{Z}_2$ spin liquid with a correlation length of $\approx 2$ unit cells. This work demonstrates that the advancement of classical high-performance computing continues to resolve long-standing questions in the quantum sciences, including those once believed to be intractable for classical processors.
\end{abstract}

\maketitle

\section{Introduction}\label{sec:intro}
The characterization of frustrated magnetic quantum ground states poses one of the longest-standing open problems in condensed-matter physics. When competing exchange interactions cannot all be satisfied, quantum fluctuations can prevent order and stabilize long-range-entangled phases with fractionalized excitations, which are known as quantum spin liquids~\cite{Anderson1973,Balents2010,Savary2017,Zhou2017,Knolle2019,Broholm2020}. Despite half a century of investigations, the ground state of these systems remains an open problem, making frustrated magnets flagship targets for quantum simulators and computers~\cite{Feynman1982,Bauer2020,Daley2022,Semeghini2021,Satzinger2021,Kattemolle2022,Bosse2022}. As quantum processors approach regimes believed to offer quantum advantage for materials research~\cite{Kim2023,King2025}, classical approaches for solving frustrated magnets have garnered increasing attention.

The spin-$1/2$ kagome Heisenberg antiferromagnet (KHAF) is an archetype of such frustrated quantum magnets. Initially, exact diagonalization of this model revealed an anomalously dense singlet spectrum~\cite{Lecheminant1997,Waldtmann1998}, prompting valence-bond crystals (VBCs) to be proposed as the ground state~\cite{Marston1991,Nikolic2003,Singh2007,Evenbly2010}. Exact diagonalization, however, is confined to small system sizes, and even with 48-sites the spectrum remains compatible with several different ground states~\cite{Lauchli2019}. Later, density-matrix renormalization group (DMRG)~\cite{White1992} calculations on wide cylinders suggest a gapped $\mathbb{Z}_2$ spin liquid as the ground state~\cite{Jiang2008DMRG,Yan2011,Depenbrock2012,Jiang2012,Sachdev1992,Lu2011}. However, parton-initialized DMRG~\cite{He2017,Zhu2018} and variational Monte Carlo~\cite{Hastings2000,Ran2007,Hermele2008,Iqbal2013,Iqbal2014} instead favor a gapless U(1) Dirac spin liquid (DSL), so distinguished because the gapless DSL has an infinite correlation length with power-law correlations, whereas a gapped $\mathbb{Z}_2$ liquid has a finite one~\cite{Hermele2008}.

\begin{figure*}
    \centering
    \includegraphics[width=\linewidth]{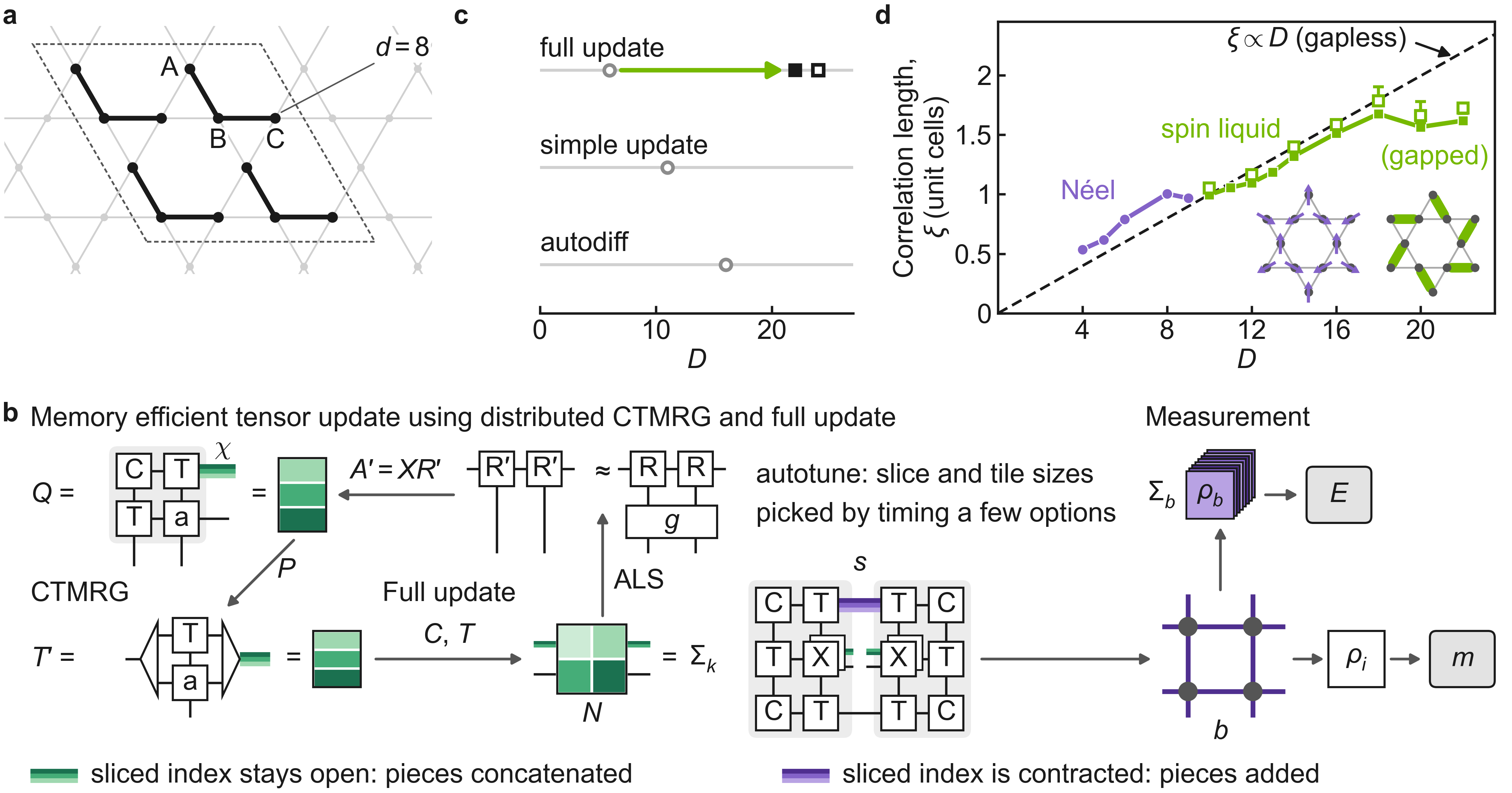}
    \caption{Revealing gapped quantum spin liquid in the KHAF. (a) Each site of iPEPS holds the three spins A, B, C of one kagome unit cell forming an iPEPS unit cell of physical dimension $d=8$. Neighboring sites share the kagome triangles, and the $2\times2$ cell (dashed) holds 12 spins. (b) One iteration of distributed iPEPS optimization: boxes are tensors (corner $C$, edge $T$, double-layer site $a$ (the site tensor $A$ merged with its conjugate) and the virtual bonds are drawn as lines. Shaded green bars denote sliced indices. Each slice is computed separately, on its own GPU. Solid green legs denote the concatenation of open indices, while purple bonds denote the summation of contracted indices. Starting from the distributed CTMRG loop, each quarter $Q$ of a $2\times2$ plaquette is built from slices of its open $\chi$ index, the projectors $P$ come from the four quarters, and the new edge tensor $T'$ (edge and site between the projectors) is built from slices of its new $\chi$ index. The tensor update addresses one bond at a time. A QR decomposition first splits each of the bond's two site tensors as $A = XR$, where $R$ keeps the physical leg and the shared bond. The norm tensor $N$ is the environment of the two $R$: the two $X$ and the $C$ and $T$ around them, with the legs from the $X$ to the $R$ (ket and bra) left open. These tensors form a left and a right half, joined by two $\chi$ bonds. $N$ is built in tiles of its open legs, and each tile is a sum over slices $s$ of one of these two bonds, which we refer to as the seam.
    ALS on $N$ gives the updated site tensors $A'$ to be used in the subsequent CTMRG cycle. 
    Once the environment is converged, the reduced density matrix $\rho_b$ of each bond $b$ of the $2\times2$ cell (eight bonds) is built separately, and the bond terms are added into the energy $E$. The magnetic moment $m$ is then calculated from from one-site density matrices $\rho_i$. (c) Previous largest bond dimension $D$ reached for KHAF iPEPS ansatz by each optimization procedure (circles)~\cite{Jahromi2020,Zhang2026}. This work achieves $D=22$ (solid square) for 
    fully-converged simulations and $D=24$ (open square) in an end-to-end benchmark, dramatically improving on previous numerical studies. (d) Correlation length, $\xi$, vs $D$. Closed squares show $\xi (\chi=D^2)$ and open squares show $\xi(\chi\rightarrow \infty)$ obtained by converging the environment for $\chi>D^2$. Small $D$ limits entanglement and caps $\xi$~\cite{Corboz2018,Rader2018}. Thus $\xi$ follows the gapless trend $\xi\propto D$ (dashed line) until it saturates at its true value ($D\ge 18$), a hallmark of gapped spin liquids.
    }
    \label{fig1}
\end{figure*}

Among other methods for identifying the KHAF ground state, symmetric tensor networks find a $\mathbb{Z}_2$ liquid~\cite{Mei2017} and neural networks propose spinon pair density waves~\cite{Duric2025}. Recent studies, with infinite projected entangled pair sates (iPEPS)~\cite{Zhang2026} and with neural-network quantum states~\cite{Sun2026,Raikos2026}, report a gapless spin liquid.  Likewise, experiments on herbertsmithite and related materials, 
have spin liquid-like properties such as fractionalized excitations without magnetic order~\cite{Shores2005,Helton2007,Han2012,Norman2016}, but demonstrate mixed evidence with respect to the presence of 
a spin gap, or the energy gap for magnetic excitations~\cite{Fu2015,Khuntia2020,Zeng2024}. Disorder makes this gap hard to see in herbertsmithite as copper ions occupy about 15\% of the zinc sites between the kagome layers~\cite{Norman2016,Han2016}, and their spins dominate the magnetic response at the low energies where the gap would be apparent if present~\cite{Han2016}. That is, whether the KHAF is a gapped or gapless system remains a thoroughly open question.

For a spin-$1/2$ model such as the KHAF, the physical index of each tensor is sufficient to exactly express every spin state, so the network's accuracy is only limited by the virtual bond dimension $D$. As such, both the memory and the run time of a calculation grow steeply with $D$. However, tensor network formulations can achieve slower scaling of $D$ by restricting the state's geometry, network structure, symmetries, or optimization environment. As DMRG is quasi-1D and cuts off two-dimensional correlations~\cite{Yan2011,Depenbrock2012,He2017}, iPEPS~\cite{Verstraete2004,Jordan2008,Orus2014,Cirac2021} are the natural two-dimensional ansatz, as they obey the area law, work in the thermodynamic limit, and permit the calculation of correlation lengths and entanglement spectra~\cite{Nishino1996,Orus2009,Corboz2014,Poilblanc2012}. On the kagome lattice, however, each cheaper variant reintroduces a limitation. For example, symmetric iPEPS~\cite{Schuch2012,Poilblanc2012,Mei2017} forbid spontaneous breaking of the symmetries they impose, and projected entangled simplex states (PESS)~\cite{Xie2014} model the 
system as SU(3) singlet states, which yields competitive energies at low cost but also constrains the entanglement spectrum.

This manuscript resolves these structural issues by using unrestricted iPEPS, so the primary efficiency-accuracy trade-off lies within our choice of tensor optimization methods. For instance, simple site-tensor update~\cite{Jiang2008SU} approximates the environment locally, which is computationally efficient but also biases the state, whereas the full update is computationally expensive but accounts for the the effect of the full environment in the tensor update~\cite{Jordan2008,Phien2015}. Additionally, variational optimization~\cite{Corboz2016,Vanderstraeten2016} and automatic differentiation~\cite{Liao2019,Naumann2024,Naumann2026} minimize the energy directly, but also struggle with high memory costs, unstable singular value decompostion (SVD), and large finite environment error. In general, the choice of optimization procedure is largely decided by the accessibility of these methods for a given $D$. For example, iPEPS is currently limited to $D=11$ when using a simple update, $D=6$ with the full update~\cite{Jahromi2020}, and $D=16$ for variational methods~\cite{Naumann2024}. Both run time and memory restrict $D$, but memory is definitively the current bottleneck of these methods. Because the candidate states differ precisely in how key properties, such as correlation lengths and order parameters, scale with $D$~\cite{Corboz2018,Rader2018,Rams2018,Vanhecke2022}, this computational bottleneck has blocked an unbiased verdict on the true nature of the KHAF ground state.

In this work we push the limits of full update iPEPS for KHAF using multi-node GPU compute. We lift the compute barriers by slicing contractions for both the corner transfer matrix renormalization group (CTMRG) and full update calculations, as well as sharding the slices across multiple GPUs and GPU nodes (Fig.~\ref{fig1}a,b). We benchmark our simulations up to $D = 24$, which demonstrate up to a $\sim1000$-fold memory reduction and $115\times$ speedup over traditional iPEPS calculations. Running on up to 64 NVIDIA GB200 GPUs, our fully-converged kagome iPEPS reaches a record-breaking $D=22$, which is, to our knowledge, by far the largest $D$ of any full-environment kagome iPEPS (Fig.~\ref{fig1}c). To fully study the system, we run fully-converged experiments of increasing $D$ that use the classical ground state as an initial ansatz and observe a clear melting of classical order with increasing $D$. In particular, the variational ground state undergoes a transition at $D\approx10$, from 120$^\circ$ Néel order to a quantum spin liquid. Three other proposed ground states which break lattice symmetries have also been proposed. Valence-bond crystals freeze singlets into a periodic pattern~\cite{Marston1991,Nikolic2003,Singh2007,Evenbly2010}, trimerized states give up and down triangles different energies~\cite{Lauchli2019}, and nematic states single out one bond direction~\cite{Clark2013}. We systematically rule them out by analyzing the symmetry of bond energies. For our KHAF iPEPS ground state the energy reaches $-0.43728\,J$ per spin at $D=22$, 0.3\% above DMRG~\cite{Depenbrock2012} and well below published energies of the 36-site valence-bond crystal, which our unit cell cannot hold~\cite{Singh2007,Evenbly2010}. For $D\ge 20$, the correlation length saturates at about two unit cells (Fig.~\ref{fig1}d), a clear signature that the KHAF ground state is a gapped spin liquid~\cite{Lieb1961,Oshikawa2000,Hastings2004}.

The rest of the paper is organized as follows. Section~\ref{sec:methods} describes the iPEPS algorithm, and explains how slicing and sharding resolve the current memory bottleneck without added approximation. Section~\ref{sec:results} presents the numerical results. After introducing the model and our ansatz (Sec.~\ref{sec:model}), we characterize the optimized states up to $D=22$ by their energy, magnetic moment, bond energies, and correlation length (Sec.~\ref{sec:groundstate}). Section~\ref{sec:neutron} proposes how our results could feasibly be measured in neutron scattering experiments. Section~\ref{sec:conclusion} summarizes our findings and their impact.

\section{Memory-efficient Parallelized \lowercase{i}PEPS Contractions}\label{sec:methods}
\begin{figure}[t]
\includegraphics[width=\columnwidth]{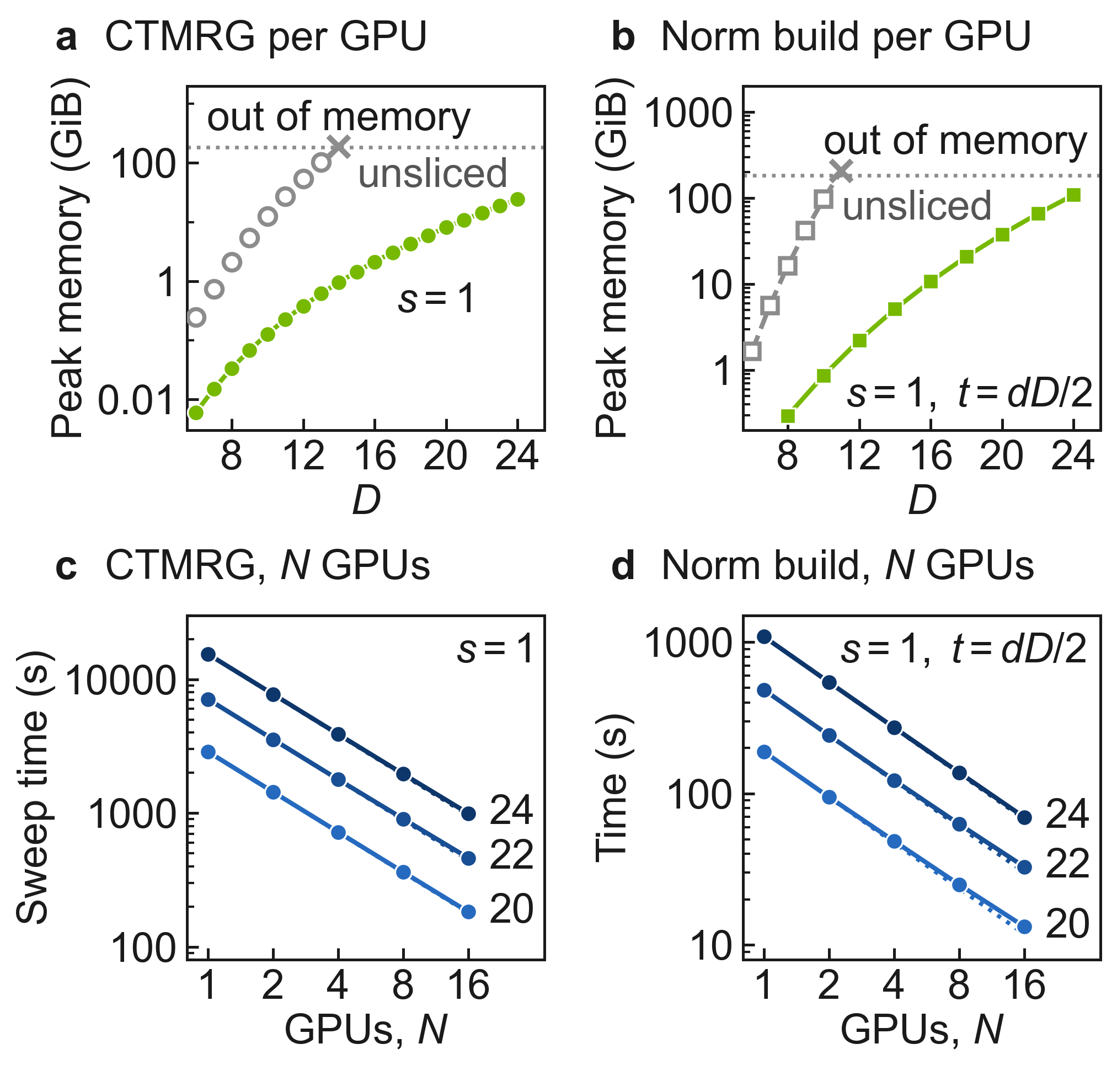}
\caption{Performance benchmarks of the two largest contractions in kagome iPEPS, the CTMRG and the norm build (with $\chi=D^2$). Dotted lines mark the 184~GiB memory capacity of one NVIDIA GB200 GPU. (a) Peak memory of a CTMRG sweep per GPU. Unsliced, the contraction holds $2d\chi^2D^4$ floating point numbers (the factor of $2$ is due to the algorithm retaining a transposed copy), such that its memory footprint surpasses the GPU's capacity at $D=14$. With the open $\chi$ index cut into slices of $b=1$ value, a slice holds $d\chi D^4b$ numbers. (b)~Peak memory of one norm build on one GPU. Unsliced, each half holds $2d^2\chi^2D^4$ floating point numbers (the factor of $2$ is due to the algorithm keeping a working copy), such that the GPU's memory is exhausted at just $D=11$. With the seam cut into slices of $s=1$ and the four open legs, of dimension $dD$, cut into tiles of $t=dD/2$, the largest intermediate holds $s\chi D^2t^2$ terms, and $D=24$ fits in just 109~GiB. (c)~Compute time of one CTMRG sweep on $N$ GPUs, with the $b=1$ slices distributed among the GPUs. (d)~Compute time of one norm build with the seam slices distributed among $N$ GPUs for $D=20$, 22 and 24. Dotted lines show ideal $1/N$ scaling.}
\label{fig2}
\end{figure}

We developed our new tensor contraction technique through extending Ace-TN version 0.1.3~\cite{Richards2025}, an open-source GPU implementation of iPEPS in PyTorch~\cite{Paszke2019}. Each site tensor, $A$, of our iPEPS framework is assigned to the three spins of one kagome unit cell, such that $A$ has physical dimension $d=8$ and the iPEPs unit cell contains $2\times2$ sites (Fig.~\ref{fig1}a, see the Supplemental Material (SM) Sec.~\ref{sm:lattice} for details). We compute the double-layer tensor network with site tensor $a = A\otimes A^*$, where $A^*$ is the element wise complex conjugate of $A$. All numerical experiments use IEEE 754 double precision floating point datatypes and set environment bond dimension $\chi \ge D^2$. One iteration has three parts, as detailed below and illustrated in Fig.~\ref{fig1}b. In traditional iPEPS calculations, memory limits the reachable $D$ with the usual environment bond dimension $\chi=D^2$, the largest intermediate tensors of the CTMRG and the full update hold $dD^8$ and $d^2D^8$ entries, respectively. 
On one NVIDIA GB200 GPU (184~GiB), for $\chi = D^2$ full update $D=10$ at 97~GiB and runs out of memory at $D=11$. The CTMRG stops at $D=14$, see Fig.~\ref{fig2}a,b. Further details of traditional iPEPS tensor contractions are provided in the SM Sec.~\ref{traditional_ipeps}. 


To overcome this memory bottleneck, we employ tensor slicing and sharding to two most memory expensive parts of iPEPS: CTMRG and norm build in full update. Additionally, slicing and sharding are used for efficient calculation of observables. If slicing, the slices are computed sequentially on a single GPU, a feature that has become available in several tensor-network contraction libraries~\cite{Gray2021}. If sharding, each GPU computes different slices. How the slices recombine depends on the cut index (Fig.~\ref{fig1}b)~\cite{Xu2021}. If the index stays open in the result, each slice is an independent result component, such that the slices must be concatenated. If the index is contracted, each slice gives a partial result, and the partial results are summed. The same set of relevant tensors is broadcasted to each GPU, which in turn computes its own share of each cut contraction. The complete result is returned to every GPU. Slicing and sharding are exact methods that redistribute and parallelize the computation without introducing further approximations.

\paragraph{Memory-Efficient Parallelized CTMRG.} The environment of each site consists of four corner tensors $C$, of size $\chi^2$, and four edge tensors $T$, of size $\chi^2 D^2$. A quarter tensor $Q$ (Fig.~\ref{fig1}b) is one $C$, two $T$ and one $a$ contracted together, resulting in a $\chi^2 D^4$-dimensional matrix where, in our treatment, $\chi\ge D^2$. In our new method, the projector $P$ is computed with a randomized SVD of the product of two $Q$s, which forms the product only through a block of vectors $v$, so that the full double-$Q$ product is never formed. We build $Q$ in $s$ slices along its $\chi$ bond and multiply each slice by $v$ as soon as it is built, so that only one slice is ever in memory at a time (Fig.~\ref{fig1}b). A slice with $s$ values of this index requires a largest intermediate tensor of just dimension $d\chi D^4 s$ ($dD^6s$ for $\chi=D^2$), rather than one of dimension $d\chi^2D^4$ ($dD^8$ for $\chi=D^2$) as in traditional CTMRG. In the product $Qv$, each slice carries its own component of the result, so the slices are concatenated. The new edge tensor $T'$ is built in slices of one of its two $\chi$ indices. This index is not summed over, so each slice gives a separate block of $T'$, and the blocks are concatenated, as for $Qv$. As the largest CTMRG intermediate now grows only as $D^6$, the theoretical peak memory for $s=1$ at $D=20$ is just 3.8~GiB, a fraction of the 1.5~TiB required for traditional CTMRG update. The experimentally measured peak memory for $s=1$ and $D=20$ is $2.13\times d\chi D^4 = 8.12$~GiB, see Fig.~\ref{fig2}a, where the factor of 2.13 comes from the algorithm retaining a transposed copy of the intermediate for the matrix multiplication.

In full numerical experiments, we set $s=D$ for $D < 18$ and $s=1$ for $D\ge18$, trading computing more slices for max intermediate size in order to manage the memory intensiveness of larger $D$. Sharding then distributes the slices of every quarter product and of every $T'$ among all GPUs. For example, in our $D=20$ experiments on sixteen GPUs, each GPU computes 25 of the 400 total slices. Because the $O(D^6)$-scaling of the randomized SVD method has already greatly reduced the memory footprint of the problem, sharding is primarily done to reduce computation time rather than memory overhead. The benefit of this parallelization scales linearly with number of GPUs, as demonstrated in Fig.~\ref{fig2}c and the SM Sec.~\ref{sm:slicing}.

\paragraph{Memory-Efficient Parallelized Norm Build.} As illustrated in Fig.~\ref{fig1}b, we cut the tensor network that is contracted to form norm tensor, $N$ in two ways: seam slicing and leg tiling (Fig.~\ref{fig1}b). See SM Sec.~\ref{traditional_ipeps} for details of norm build and full update. In seam slicing, the network's left and right halves are joined by two $\chi$ bonds, one of which we slice and refer to as ``the seam''. The seam is cut into slices of width $s$, such that $N$ is the sum of their contributions. In leg tiling, the four open legs of $N$, each of dimension $dD$, are cut into tiles of width $t$, and the tiles are concatenated to assemble back $N$ for alternating least squares (ALS). The maximum intermediate size of computing each half is then of dimension $s\chi D^2t^2$ rather than $\chi^2D^2(dD)^2$. That is, our method reduces one factor $\chi$ to $s$ and each factor of $dD$ to $t$. The leanest plan, $s=1$ and $t=dD/2$, leaves $d^2\chi D^4/4$ entries, which grows as just $O(D^6)$, thus achieving the same favorable memory scaling as the CTMRG slices.

Similarly, the estimated theoretical peak memory for $D=20$ is just 7.6~GiB, in contrast the 11.9~TiB required for the unsliced tensors in traditional norm building. In Fig.~\ref{fig2}c, we measure the norm-build peak memory as 38~GiB where the factor of 5 arises from the GPU also holding a transposed copy for the matrix multiplication, the right half of the previous slice, and $N$ with its inputs. Using our efficient norm-build method, a single GPU can compute $D=24$ using just 109~GiB (Fig.~\ref{fig2}c). In our full numerical experiments, a planner selects $s$ and $t$ by making plans that include no cut, seam slices only, tiles only, or both, each at a few fixed widths. It keeps the candidate plans whose predicted memory fits in a set share of the free GPU memory. At the first norm build, it runs one complete build with each of these plans and keeps the fastest for all later builds.

To shard the norm build, we distribute the seam slices among the GPUs. Each GPU computes the contribution of its own slices to every tile of $N$. These partial sums are summed on one lead GPU, which assembles $N$. The resulting speedup is nearly linear with the number of GPUs used (Fig.~\ref{fig2}d). For example, experiments with $D=24$ take 1087~s to run on one GPU and just 70~s to run on sixteen GPUs, a parallel efficiency of 98\%. Like in the CTMRG calculations, sharding the seam reduces the compute time of the calculation, but not its memory overhead. The positive approximation, gauge fixing, and ALS run without sharding on the lead GPU that accumulates $N$, which then broadcasts $A'$ at the start of the next iteration. Further details are available in the SM Sec.~\ref{sm:slicing}. 

\paragraph{Efficient Parallelized Observable Calculation.} The magnetic moment, $m$ is calculated from the one-site reduced density matrices $\rho_i$, the energy $E$ is comprised of two-site terms calculated from reduced density matrices $\rho_b$ (Fig.~\ref{fig1}b, measurement). At $D=20$, the two-site bond density matrices required for energy calculations comprise 99.6\% of observable calculation time. To parallelize this step, we distribute the eight bonds of the unit cell among the GPUs in turn. With fewer than eight GPUs, some GPUs compute two or more bonds. With eight or more, each GPU computes at most one bond, with others idling. The bond energies and two-site expectation values are then summed across all GPUs. As the one-site density matrices only comprise 0.4\% of the total observable calculation time, we leave this unparallelized, although distributing it would trivially follow the same scheme as the two-site terms. At $D=20$ and on 16 NVIDIA GB200 GPUs, a sliced and sharded measurement gave a speed up of $51\times$ compared to unparallelized observable calculations.

\section{Results}
\label{sec:results}

\subsection{Model and ansatz}
\label{sec:model}

We study the spin-$1/2$ Heisenberg antiferromagnet on the kagome lattice, with Hamiltonian,
\begin{equation}
H=J\sum_{\langle ij\rangle}\mathbf{S}_i\cdot\mathbf{S}_j ,
\label{eq:H}
\end{equation}
where the sum runs over nearest-neighbor pairs and we assume $J=1$ throughout. The kagome lattice is formed by corner-sharing triangles where neighboring triangles share only one vertex (Fig.~\ref{fig1}a). Each nearest-neighbor bond belongs to exactly one triangle, so the Hamiltonian is a sum over triangles. The ground state is therefore governed by geometric frustration that depends on whether the energy of every triangle can be minimized simultaneously, and on the resulting ground-state degeneracy.

Classically, an antiferromagnetic system with triangularly arranged spins has its lowest energy when the three spins point $120^\circ$ apart. For instance, on the triangular lattice with edges connecting adjacent points, fixing just one triangle fixes the direction of every spin. The kagome triangles, in contrast, are corner-sharing and neighboring triangles share only one spin. Fixing the spins of one triangle therefore leaves the other two spins of each neighboring triangle free to rotate together about the shared spin. For example, for coplanar spins, in which every spin points along one of three directions $120^\circ$ apart and every triangle holds one spin of each. A closed loop of spins that alternate between two of these directions can be rotated together about the third direction, out of the plane, without changing the energy. The number of classical ground states therefore grows exponentially with the size of the lattice~\cite{Chalker1992}. Energy alone cannot choose among them, fluctuations must lift the degeneracy.

For spin $1/2$, quantum fluctuations are stronger than any larger spin, and two spins can pair into a singlet state, which is an entangled state with zero total spin. A triangle with a singlet on one bond has energy $-3J/4$. The pair has no net spin, so its bonds to the third spin costs zero energy. This is the lowest energy a triangle can have, shared by all its states with total spin $1/2$. Three spins at $120^\circ$ reach $-3J/8$. However, not every spin triangle can be in a singlet state at the same time, as a spin can pair with only one partner, so a lattice of $\mathcal{N}$ spins can hold at most $\mathcal{N}/2$ singlets. Following the same counting argument, each singlet lies in one triangle, and there are $2\mathcal{N}/3$ triangles. A state in which every spin forms a singlet with a neighbor is called a nearest-neighbor valence-bond state. It has the maximum number, $\mathcal{N}/2$, of singlet states, yet one fourth of all spin triangles within it have no singlet state. With an energy of $-3J/4$ per singlet, its average energy is $-3J/8$ per spin, of which there are $2^{\mathcal{N}/3+1}$ such states~\cite{Elser1993,Misguich2002}. As in the classical case, exponentially many states share one energy.

No exact solution is known for the ground state of Heisenberg model on kagome lattice, in Eq.~\ref{eq:H}. But DMRG calculations on cylinders with circumferences of up to 17 lattice spacings estimate the ground state energy at $-0.4386(5)$ per spin~\cite{Depenbrock2012}. The ground state energy is below the nearest-neighbor valence-bond energy, $-3J/8$, which occurrs because spins resonate among valence-bond states. Moreover, the state is classified based on the nature of the type of resonance that it undergoes. If the resonance is confined to a repeating pattern, the singlets form a valence-bond crystal, which breaks the translation symmetry of the lattice, as its pattern repeats only over a larger unit cell~\cite{Marston1991,Singh2007}. If the resonance spreads over the whole lattice, the state is a spin liquid. If instead the quantum fluctuations are too weak, a N\'eel order survives. Because the unit cell holds three spins $1/2$, a state that breaks no symmetry must be gapless (Dirac spin liquid) or topologically ordered ($\mathbb{Z}_2$ spin liquid)~\cite{Lieb1961,Oshikawa2000,Hastings2004}.

While all of these states have nearly the same neighboring correlations and thus energies, their behavior can be seen to differ at long distances. In particular, the Néel order has a nonzero ordered moment 
\begin{equation}
m=\frac{1}{\mathcal{N}}\sum_{i=1}^{\mathcal{N}}\bigl|\langle\mathbf{S}_i\rangle\bigr| ,
\label{eq:m}
\end{equation}
and breaks spin-rotation symmetry, while a valence-bond crystal has a periodic modulation of the bond energies $\langle\mathbf{S}_i\cdot\mathbf{S}_j\rangle$ and breaks lattice translation symmetry, whereas a spin liquid has neither and breaks no symmetry. In fact, the spin correlations of a spin liquid decay with distance $r$ as a power law, $\langle\mathbf{S}_0\cdot\mathbf{S}_r\rangle\propto r^{-2\Delta}$, in the gapless case and exponentially, $\langle\mathbf{S}_0\cdot\mathbf{S}_r\rangle\propto e^{-r/\xi}$, in the gapped case, where $\Delta$ is the scaling dimension of the spin operator and $\xi$ is the correlation length.

Discerning between such phases of quantum matter requires a simulation that works on the infinite lattice, and imposes no symmetry. Our selection of iPEPS calculations in this manuscript is motivated by the fact that they satisfy these requirements. We group the three spins $A$, $B$ and $C$ of each kagome unit cell into one iPEPS site with $2^3=8$ states (Fig.~\ref{fig1}a). Our iPEPS unit cell of $2\times2$ sites holds 12 spins in four independent tensors, and no symmetry is imposed. For example, it can hold the $120^\circ$ order with $\mathbf{q}=0$ and a 12-site valence-bond crystal, the two orders whose correlations decay most slowly in Dirac spin liquids~\cite{Song2019}. Topological order is also within reach of our ansatz, as the $\mathbb{Z}_2$ resonating-valence-bond state is an exact iPEPS at D=3~\cite{Schuch2012,Poilblanc2012}. At finite $D$, an iPEPS always has a finite correlation length, so the correlations of gapless and gapped spin liquids decay exponentially~\cite{Corboz2018,Rader2018}. However, a gapless state presents as a correlation length that keeps growing with $D$, whereas a gapped state's correlation length saturates with large values of $D$. 

We initialize every optimization loop with the same product state, the coplanar $120^\circ$ state with wave vector $\mathbf{q}=0$. In each unit cell, the spins $A$, $B$ and $C$ (Fig.~\ref{fig1}a) point at $30^\circ$, $150^\circ$ and $270^\circ$ from the $z$-axis in the $xz$ plane, and all unit cells are identical (see the SM Sec.~\ref{sm:lattice} for details). This product state is one of the classical ground states, with energy $-J/4$ per spin. Simulations with each $D$ are initialized separately from this state. In particular, we start from an ordered state to ensure a rigorous probe of order, as any loss of order must thus come from the evolution. We refer readers to the SM Sec.~\ref{sm:runs} for the simulation parameters used for the fully-converged simulations. 

\begin{figure*}
    \centering
    \includegraphics[width=\linewidth]{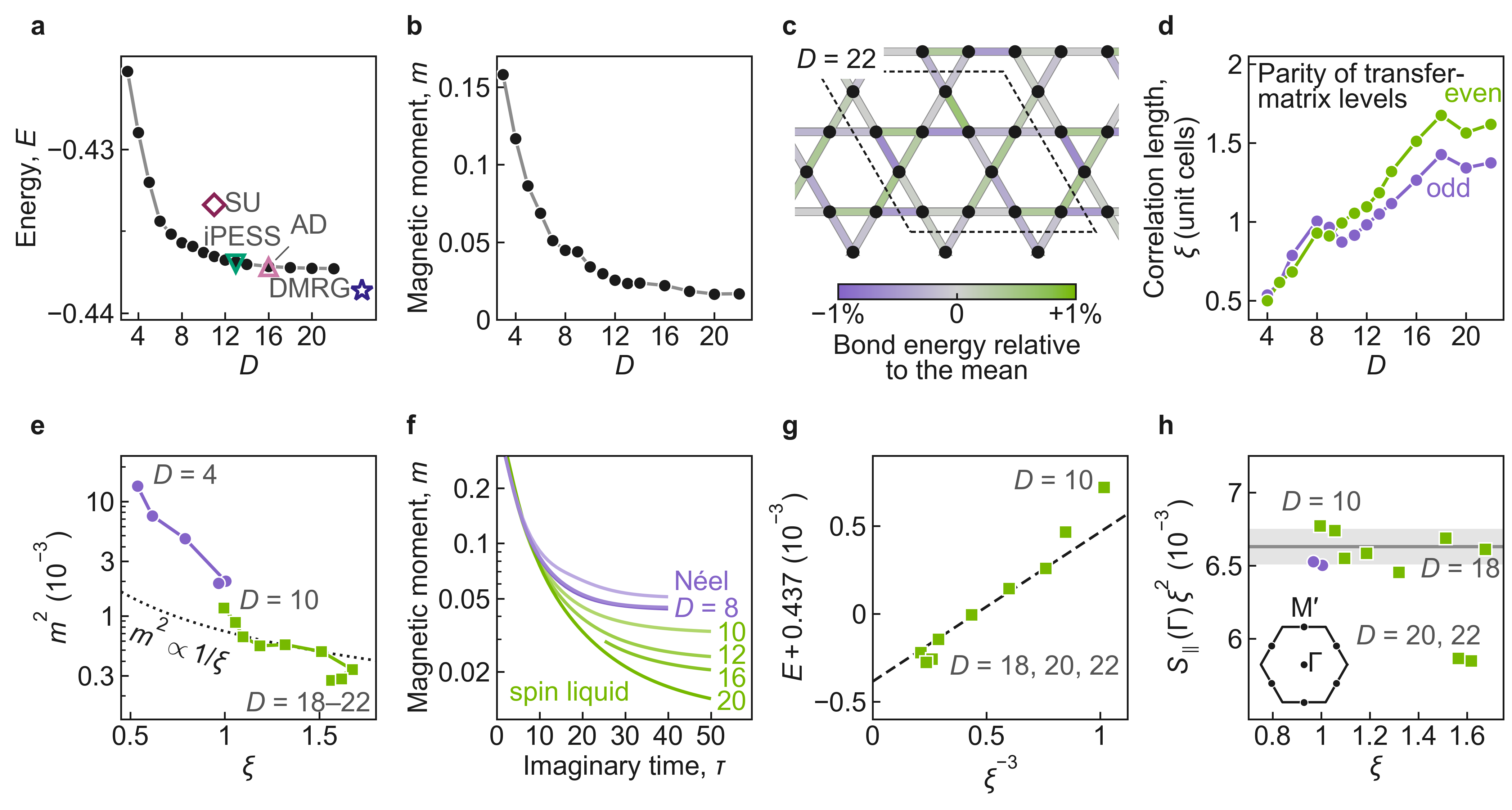}
    \caption{Properties of the iPEPS optimized states at environment bond dimension $\chi=D^2$. (a)~KHAF iPEPS ground state energy per spin $E$ along with published energies from the simple update (SU)~\cite{Jahromi2020}, iPESS~\cite{Jahromi2020}, automatic differentiation (AD)~\cite{Zhang2026}, and DMRG~\cite{Depenbrock2012}. Our ground state energy estimate from D=22 iPEPS remains 0.3\% above DMRG estimate. (b)~Magnetic moment per spin $m$ decays with growing $D$, as expected for spin liquid. (c)~Variation of bond energies $\langle\mathbf{S}_i\cdot\mathbf{S}_j\rangle$ of the $D=20$ state on the lattice of Fig.~\ref{fig1}a from the mean $-0.2186$. Variation is within $0.6\%$ of the mean, indicating a symmetric state and ruling out valence bond crystal and trimerization. (d)~Correlation lengths $\xi_{\rm odd}$ (purple) and $\xi_{\rm even}$ (green) of the parity resolved slowest transfer-matrix levels. The crossover is a signature of melting of classical order and spin liquid taking over at $D\approx10$. (e)~Square of magnetic moment, $m^2$ vs correlation length, $\xi$. The variational state jumps from the N\'eel (purple) to the spin liquid (green) order between $D=9$ and $D=10$. At $D\ge20$, $m^2$ continues to fall while $\xi$ stalls, the combination of which is a signature of a gapped spin liquid below the dashed line that shows $m^2\propto 1/\xi$, the expected behavior of a Dirac spin liquid. (f)~Evolution of $m$ vs the imaginary time of the full update. At all $D$, the variational state starts with classical order that progressively melts with each tensor update, with spin liquids taking over at $D\approx10$. (g)~KHAF ground state energy vs $\xi^{-3}$ for $D=10$--22. For a gapless spin liquid, $E$ and $\xi^{-3}$ follow a linear trend (see Eq.~\eqref{eq:fcls}). However, $D=18, 20,22$ fall away from this linear trend. (h)~$S_\parallel(\Gamma)\xi^2$ vs $\xi$, where $S_\parallel(\Gamma)$ is the in-plane part of Eq.~\eqref{eq:sq} at $\Gamma$ which is the fluctuation of the total in-plane spin, per spin. A gapless state gives a constant $S_{||}(\Gamma)\xi$, denoted here by gray line drawn here as mean of $S_{||}\xi^2$ for $D=10$--16 (gray band is corresponding standard deviation).}
    \label{fig3}
\end{figure*}

\subsection{The ground state up to $D=22$}
\label{sec:groundstate}

We characterize the optimized states through four quantities: the energy, the magnetic moment, the bond energies, and the correlation length (Fig.~\ref{fig3}a-d). Each quantity is computed from the converged environment of the final tensors (Sec.~\ref{sec:methods}).

Fig.~\ref{fig3}a shows the energy per spin as a function of $D$. This quantity decreases monotonically, from $-0.42522$ at $D=3$ to $-0.43728$ at $D=22$. The decrease in energy slows at large $D$ as energy depends only on nearest-neighbor correlations, the effect of which is already captured at smaller $D$. Conversely, a larger $D$ is required to capture correlations at long distances, such that large $D$ have a more measurable effect on correlation lengths. Our D=22 energy estimate lies 0.3\% above the DMRG estimate~\cite{Depenbrock2012} (see star in Fig.~\ref{fig3}a). DMRG gives a lower energy estimate because in quasi-1D its environment is exact, whereas iPEPS approximates the 2D environment. We also compare the calculated energies with published iPEPS and iPESS energies~\cite{Jahromi2020,Zhang2026,Liao2017}, see Fig.~\ref{fig3}a.

Fig.~\ref{fig3}b details the behavior of the magnetic moment $m$ of Eq.~\ref{eq:m}. In the classical Néel state that the system was initialized with, $m=1/2$. By $D=3$ and $D=20$, $m$ has fallen to 0.158 and 0.0165, respectively, the latter of which is about 3\% of the classical value. Strikingly, the rate of $m$ reduction is not constant, evidenced by it dropping 22\% between $D=9$ and $D=10$, after being preceded by an only 2\% reduction between $D=8$ and $D=9$. As shown in Sec.~\ref{sec:melting}, this feature is due to the abrupt melting of classical order with increasing $D$, which increases the simulation's ability to capture quantum behavior, ultimately resulting in spin liquid characteristics dominating the ground state.

In Fig.~\ref{fig3}c, we show the 24 bond energies of the $D=22$ state. All lie within 0.6\% of their mean, $-0.2186$, inferring that the iPEPS ground state is symmetric and ruling out the valence-bond crystal that would instead require them to differ by tens of percent, because a singlet bond has energy $-3J/4$ and a bond between two singlets has zero. Up and down triangles have the same energy up to 0.03\%, which excludes trimerization. A trimerized state splits these energies~\cite{Liu2015,Changlani2015}. The bond energies of the three directions agree within 0.6\%, which excludes nematic order.  A larger iPEPS unit cell would open further candidates, such as $\sqrt{3}\times\sqrt{3}$ Néel order~\cite{Sachdev1992,Chubukov1992} and the 36-site valence-bond crystal~\cite{Marston1991,Nikolic2003,Singh2007,Evenbly2010}. The small spread that remains comes from the coarse-graining of kagome lattice sites, which makes bonds inside a site 0.2\% weaker than bonds between sites. This bias is the same in every cell and breaks no symmetry. At small $D$, the pattern of variation in bond energy changes quickly as classical order melts and quantum fluctuations take over. However, in the spin liquid regime at $D\ge 10$, the pattern remains the same, and variation decreases with $D$ (see the SM Sec~\ref{sm:bonds}).

The system's correlation length $\xi$ measures how far spin correlations reach. 
An iPEPS carries correlations between distant sites only through bonds of finite dimension $D$ and $\chi$, which limits how far they reach, and thus every correlation decays exponentially at long distance~\cite{Corboz2018,Rader2018}. The decay rates are set by the transfer matrix $\mathbb{T}$, a column of the network, two lattice constants wide, closed above and below by the environment. Two spins $r$ lattice constants apart along a row are separated by $r/2$ copies of $\mathbb{T}$. Their product is dominated by the two largest eigenvalues of $\mathbb{T}$, $\lambda_1$ and $\lambda_2$, so the slowest-decaying correlations fall off as $|\lambda_2/\lambda_1|^{r/2}=e^{-r/\xi}$~\cite{Rader2018}. In Fig.~\ref{fig1}d, we show $\xi$ as a function of $D$. At an environment bond dimension $\chi=D^2$ (solid circles), $\xi$ grows from 0.54 at $D=4$ to 1.62 at $D=22$. In Fig.~\ref{fig1}d, open squares show the extrapolated correlation length at $\chi\to\infty$ obtained by converging $\xi$ at $\chi>D^2$. At every $D$, $\xi$ stays below two lattice constants, and correlations in these states remain short ranged. Together, Fig.~\ref{fig3}c and Fig.~\ref{fig1}d show that the states at large $D$ have neither magnetic nor valence-bond order, and that their correlations are short ranged, as expected for a gapped spin liquid (also see Sec~\ref{sec:gap}). 

\subsection{Melting of the Néel order}
\label{sec:melting}
As shown in Fig.~\ref{fig3}b, the change in the magnetic moment abruptly slows between $D=8$ and $D=9$, and then drops again at $D=10$. To investigate this further, we resolve the correlations of each state by symmetry. For an operator $O$ between two sites that are $r$ lattice constants apart along a given row, expanding the  correlation of $O$ in all eigenvalues of $\mathbb{T}$, $\lambda_1>|\lambda_2|\ge|\lambda_3|\ge\dots$, gives
\begin{equation}
\langle O_0O_r\rangle-\langle O_0\rangle\langle O_r\rangle=\sum_{k\ge2}c_k(O)\Bigl(\frac{\lambda_k}{\lambda_1}\Bigr)^{r/2}.
\label{eq:corr}
\end{equation}
Each level $k$ is a channel that decays over length $\xi_k=-2/\ln|\lambda_k/\lambda_1|$, with a weight $c_k(O)$ set by the operator. The slowest channel, $k=2$, gives the correlation length $\xi$ shown in Fig.~\ref{fig1}d. Because our tensors are real, $\mathbb{T}$ is unchanged when its ket and bra layers are exchanged, and every level is even or odd under this exchange. The exchange turns an operator into its transpose, which changes the sign of $S^y$ only. The spin $S^y$ therefore couples only to odd levels, and other spins and the bond energies couple only to even levels. We compute the 16 leading levels of each $\mathbb{T}$ and assign each its parity from the operators that couple to it. The slowest level of each parity gives the corresponding $\xi_{\rm odd}$ and $\xi_{\rm even}$.

In Fig.~\ref{fig3}d, we show $\xi_{\rm odd}$ and $\xi_{\rm even}$ as functions of $D$. Up to $D=9$, the slowest level is odd. The longest-range correlations are those of $S_y$ spin. This is expected for a coplanar magnet on this lattice, whose cheapest fluctuations rotate loops of spins out of the $x-z$ plane (Sec.~\ref{sec:model}). From $D=10$ on, the slowest level is even, and its weight lies mainly in bond-energy correlations. This parity reveals the melting of classical order where the states up to $D=9$ have Néel order and those from $D=10$ on are spin liquid, as demonstrated in Fig.~\ref{fig3}e by a sudden decrease in $m^2$ with little change in $\xi$. Furthermore, melting of classical order and emergence of spin liquid with increasing $D$ can also be tracked with the evolution of magnetic moment under the full update, as displayed in Fig.~\ref{fig3}f. At all $D$, the variational state starts with classical order, which melts as tensors are updated. For small $D$ where the virtual bond is insufficient to capture the underlying physics, the representation saturates and the classical order is retained. Conversely, for $D\ge10$, the spin liquid phase emerges.



\subsection{Gapped spin liquid}
\label{sec:gap}
We have now established that increasing $D$ melts the classical order in the iPEPS ground state, allowing spin liquid characteristics to emerge. In what follows, we analyze the simulations to determine whether the spin liquid is gapped or gapless. The first distinguishing feature follows from correlation length, $\xi$, in Fig.~\ref{fig1}d. For small $D$, $\xi$ increases for gapped and gapless states, however, $\xi$ saturates for gapped spin liquids while, in a gapless state, $\xi$ continues growing without bound (dashed line in Fig~\ref{fig1}d). In our simulations, we find that $\xi$ saturates around $D=18$, indicating that the spin liquid is gapped. For instance, $\xi (\chi \to \infty)$ grows in proportion to $D$ up to $D=18$, as in a gapless state. The dashed line in Fig.~\ref{fig1}d is $\xi=0.0997D$ fitted to $D=10$--16 and passes within 3\% of $D=12$--18. At $D=20$, however, $\xi (\chi=D^2)=1.66$, which is well below the 1.99 that the line predicts.

The second distinguishing feature between gapped and gapless spin liquids follows from the system's energy. In a gapless state, finite-correlation-length scaling follows~\cite{Corboz2018,Rader2018}
\begin{equation}
E=E_\infty+a\,\xi^{-3},
\label{eq:fcls}
\end{equation}
where the second term is the energy cost of cutting the critical state off at $\xi$. In a gapped state, $E$ instead keeps falling after $\xi$ has saturated, so the states drop below this form. In Fig.~\ref{fig3}g, we show $E$ against $\xi^{-3}$. The states with $D=12$, 14, 16 and 18 lie on a straight line to within $6\times10^{-6}$, as Eq.~\eqref{eq:fcls} predicts for a gapless state. However, $D=20$ and 22 lie below the line. To reach the dashed line, D=20 would need $\xi=1.88$ at $\chi=D^2$ instead of 1.66.

The third distinguishing feature, summarized in Fig.~\ref{fig3}e, follows from the magnetic moment. Every finite-$D$ state breaks spin rotation and thus carries a moment, even in a spin liquid. When $\xi$ is limited by $D$, as in a gapless state, finite-correlation-length scaling ties this moment to $\xi$~\cite{Corboz2018,Rader2018}. Such a state follows the spin correlations of the ground state up to a distance of about $\xi$ and, beyond it, they stop decaying and stay at $m^2$. The squared moment is therefore roughly the spin correlation of the ground state at distance $\xi$. With long-range order, spin waves make this correlation approach $m_\infty^2$ as $1/\xi$ in two dimensions, so that
\begin{equation}
m^2=m_\infty^2+\frac{b}{\xi}.
\label{eq:mxi}
\end{equation}
Without long-range order, $m_\infty=0$, and the moment vanishes only as $\xi$ grows without bound. In a gapped state, $\xi$ instead saturates at its physical value, and the moment keeps falling at fixed $\xi$. In Fig.~\ref{fig3}e, which shows $m^2$ against $\xi$, the spin-liquid states with $D=12$, 14 and 16 lie on Eq.~\eqref{eq:mxi} with $m_\infty=0$ to within 2\%. $D=18$ falls 22\% below this curve and $D=20$ is 42\% below. From $D=16$ to 20, $m^2$ falls by 44\% while $\xi$ grows by only 3.5\% at $\chi=D^2$, On the curve, this fall would need $\xi$ to grow by 78\%. The moment thus continues to fall at nearly stalled $\xi$, as in a gapped spin liquid.

Crucially, the correlation length, the energy, and the magnetic moment all depart from the gapless forms for $D\ge20$. We conclude that the ground state is a gapped spin liquid, with a correlation length of about 1.7 lattice constants. It breaks no symmetry and has half-odd-integer spin per unit cell, so it must be topologically ordered. The simplest such state is a $\mathbb{Z}_2$ spin liquid.

\subsection{Experimental Signatures}
\label{sec:neutron}
Experimentally, the gapped spin liquid of Sec.~\ref{sec:gap} would show no magnetic order and a gapped continuum of excitations. Neutron scattering is the most direct probe of a spin liquid. Herbertsmithite, the most studied kagome material, shows no magnetic order down to 50~mK~\cite{Helton2007}, and neutron scattering indeed finds a continuum of excitations spread over much of the Brillouin zone~\cite{Han2012}. Whether this continuum has a gap is disputed. None is seen down to 0.1--0.25~meV~\cite{Helton2007,Han2012}, but at such energies the scattering is dominated by Cu impurities on the Zn sites. Once these are separated, the kagome layers are consistent with a gap of about 0.7~meV~\cite{Han2016}. NMR shifts of the kagome planes have been read both ways~\cite{Fu2015,Khuntia2020}. In a related material, a conical continuum has been read as Dirac spinons, though not at the wavevectors the nearest-neighbor model predicts~\cite{Zeng2024}.

Energy-integrated neutron scattering measurements observe the equal-time structure factor:
\begin{equation}
S(\mathbf{q})=\frac{1}{N}\sum_{i,j}e^{i\mathbf{q}\cdot(\mathbf{r}_i-\mathbf{r}_j)}\bigl(\langle\mathbf{S}_i\cdot\mathbf{S}_j\rangle-\langle\mathbf{S}_i\rangle\cdot\langle\mathbf{S}_j\rangle\bigr),
\label{eq:sq}
\end{equation}
where $N$ is the number of spins and $\mathbf{r}_i$ is the position of spin $i$. The subtracted term carries the magnetic Bragg peaks, which vanish with $m$, and what remains is the diffuse intensity. We write $S_\parallel$ for the component of $S$ from the $x-z$ spin components and compute it from corresponding spin expectation values (also see the SM Sec.~\ref{sm:sq} for details). We next use $S_\parallel$ of our states as a test of whether the spin liquid is gapped.

The signatures of a spin gap show up markedly at the $\Gamma$-point (see Fig.~\ref{fig3}g, inset), where $S$ is the fluctuation of the total spin. The $S_{||}(\Gamma)$ vanishes in a singlet ground state, and our calculated $S_{||}(\Gamma)$ is finite because a finite-$D$ state breaks spin rotation. Because the total spin is conserved, a gapless state at finite $\xi$ has $S(\Gamma)\propto\xi^{-2}$~\cite{Rader2018}. In Fig.~\ref{fig3}h, $S_\parallel(\Gamma)\xi^2$ stays nearly constant from $D=10$ to 18, as in a gapless state, and $D=20, 22$ fall well below it. A gapless state lowers $S(\Gamma)$ only by growing $\xi$, so this drop at nearly constant $\xi$ signals a spin gap.

In a neutron experiment, magnetic Bragg peaks are absent. In the energy-integrated intensity, the gap shows only at long wavelengths. There, total-spin conservation gives $S(\Gamma)=3T\chi_{\rm u}$ at temperature $T$, where $\chi_{\rm u}$ is the uniform susceptibility per spin, and the thermal length, $\propto1/T$, plays the role of $\xi$. A gapless state then has $S(\Gamma)\propto T^2$, that is $\chi_{\rm u}\propto T$, as computed for the Dirac liquid~\cite{Hermele2008}. Our $D=22$ state is on the gapped side. On cooling, the long-wavelength intensity and the susceptibility of the kagome planes should vanish exponentially with $T$ once $T$ falls below the spin gap, as one NMR study reports~\cite{Fu2015} and another disputes~\cite{Khuntia2020}. Further neutron scattering studies can test this in the low-energy response near $\Gamma$. Recent neutron scattering on Zn-barlowite, which separates kagome from impurity correlations, finds spectra consistent with a gap~\cite{Breidenbach2025}, and cleaner kagome materials~\cite{Tanaka2026} and quantum simulators that already probe $\mathbb{Z}_2$ spin liquids~\cite{Semeghini2021} put the gapped liquid predicted here within experimental reach.

\section{Conclusion}\label{sec:conclusion}
We have optimized an unrestricted iPEPS of the KHAF with the full update up to $D=22$, the largest $D$ ever simulated for unrestricted iPEPS. We achieve this by introducing a new contraction method that incorporates slicing the CTMRG and norm-tensor contractions and then sharding the slices across multiple GPUs. Our large scale tensor network simulation elucidates how classical order melts into a spin liquid, realizing its underlying quantum nature. Given the saturated correlation at large $D$, along with its corresponding relation with energy and magnetization, we conclude that the ground state of KHAF is a $\mathbb{Z}_2$ spin liquid. Reaching $D\ge20$ with an unrestricted iPEPS for the first time reveals the gap that was inaccessible to earlier studies~\cite{Liao2017,Jahromi2020,Hu2026,Zhang2026}. Our study analyzes possible candidates that a $2\times 2$ unit cell can hold. A larger iPEPS unit cell would open further candidates, such as $\sqrt{3}\times\sqrt{3}$ Néel order and the 36-site valence-bond crystal. 

Until this study, such large bond dimensions had been out of reach for even performant simulations because full-environment contractions form a memory bottleneck long before they are compute-limited. Slicing removes this memory bottleneck without added approximation, rendering the calculation compute-limited. We in turn address compute speed by sharding, which parallelizes the contractions over many GPUs. The scalability of the full update thus becomes compute limited and grows with the number of GPUs, rather than being quickly limited by a single-device memory bottleneck.

As these contractions are the core of nearly every iPEPS algorithm, from variational optimization to finite-temperature and real-time evolution, our same strategy can be readily applied to all such calculations. Our analysis also reveals why this evidence had not come to light in earlier studies: a gapped liquid looks gapless until a sizeable bond dimension resolves its correlation length. Based on our findings, kagome materials close to the nearest-neighbor model should therefore show a spin gap, while gapless signatures would point to perturbations beyond it or to disorder. 

Our results represent a noteworthy breakthrough in the quantum computing sciences, as they give quantum simulations of this flagship problem a controlled classical reference. Moreover, they demonstrate that the classical study of quantum materials still has ample room to advance with improving GPU hardware and algorithms, raising the bar on quantum problems addressable with classical resources. Perhaps most interestingly, in this manuscript, we have used large scale unrestricted tensor network simulations, which retain the full 2D entanglement spectrum, to identify a $\mathbb{Z}_2$ spin liquid. In particular, we have shown that this state, which has the topological order required by the toric code (the periodic-boundary version of the famed quantum-error correcting surface code) emerges from Heisenberg exchange alone. This makes the KHAF a natural target for preparing and probing topological order and related error-correction schemes, on quantum hardware.

\begin{acknowledgments}
The authors the NVIDIA DGX Cloud team for GB200 compute resources on Oracle Cloud Infrastructure. The authors also thank thank the cluster support team of the NVIDIA Accelerated Quantum Research Center (NVAQC) for GB200 compute resources. Additionally, the authors thank Kirk Watrous, Tao Song and Vassilios Pantazopoulos for a dedicated NVAQC 64-GPU reservation for the $D=22$ calculation.

The authors acknowledge the use of Claude Code to assist in
coding tasks and figure generation. The authors are responsible for the content of
the manuscript and its results.
\end{acknowledgments}

\bibliographystyle{unsrt}
\bibliography{references_main}

\onecolumngrid
\newpage
\pagebreak
\widetext
\setcounter{equation}{0}
\setcounter{figure}{0}
\setcounter{table}{0}
\setcounter{page}{1}
\makeatletter
\setcounter{section}{0}
\renewcommand{\thesection}{S\arabic{section}}
\renewcommand{\theequation}{S\arabic{equation}}
\renewcommand{\thefigure}{S\arabic{figure}}
\renewcommand{\bibnumfmt}[1]{[S#1]}
\begin{center}
\textbf{Supplemental Material for ``The Kagome Heisenberg Antiferromagnet May Be a Gapped Spin Liquid: Evidence from Unrestricted Tensor Networks''}
\end{center}

\section{Coarse-grained lattice and ansatz}
\label{sm:lattice}

\begin{figure*}[h]
\includegraphics[width=\textwidth]{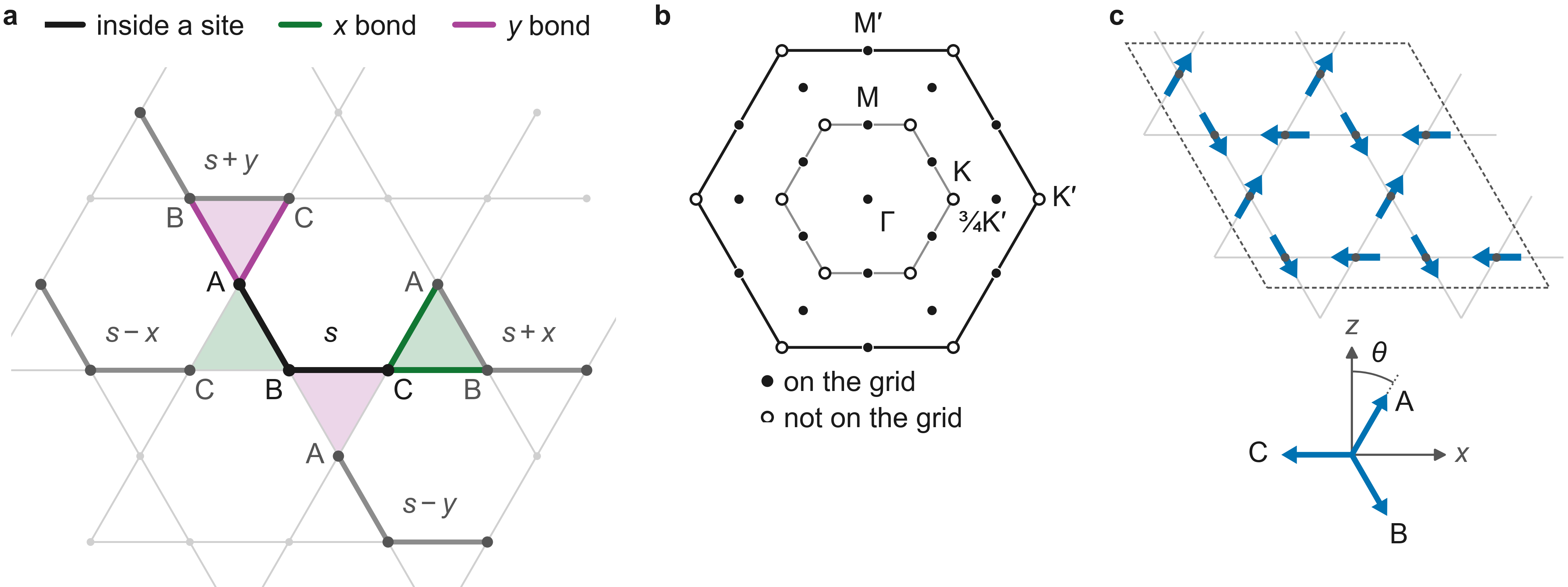}
\caption{Lattice, wavevectors and initial state.
\textbf{a}~Site $s$ of the iPEPS and its four neighbors. Each site holds the spins $A$, $B$ and $C$ of one unit cell, joined by the two bonds inside it (thick lines). Site $s$ owns six bonds: two inside it (black), two on its $x$ bond to $s+x$ (green) and two on its $y$ bond to $s+y$ (purple). Shaded: the four triangles that contain spins of $s$. Up triangles (green) sit on $x$ bonds and down triangles (purple) on $y$ bonds, and each contains one bond inside a site.
\textbf{b}~The extended Brillouin zone (black), twice the size of the first zone (gray). Filled: the grid of 16 wavevectors that the $2\times2$ cell resolves: $\Gamma$; the six M points; six points three quarters of the way from $\Gamma$ to the corners K$'$; and the six M$'$ points, which pair up into three grid points. Open: the zone corners K and K$'$, which are not on the grid.
\textbf{c}~The initial state on the $2\times2$ cell (dashed). The spins lie in the $xz$ plane of spin space, drawn with $z$ up. In every site, $A$, $B$ and $C$ point at $\theta$, $\theta+120^\circ$ and $\theta+240^\circ$ from $z$, with $\theta=30^\circ$.}
\label{figS1}
\end{figure*}

\paragraph{Lattice.} We measure lengths in units of the nearest-neighbor distance. The kagome Bravais lattice then has primitive vectors $\mathbf{a}_1=(2,0)$ and $\mathbf{a}_2=(-1,\sqrt3)$, so the lattice constant used in the main text is 2. The three spins of the unit cell with origin $\mathbf{R}_s$ sit at $\mathbf{R}_s+\mathbf{r}_\nu$, with $\mathbf{r}_A=\mathbf{a}_2/2$, $\mathbf{r}_B=0$ and $\mathbf{r}_C=\mathbf{a}_1/2$. Site $s$ of the iPEPS holds these three spins, and the sites form a square lattice whose $x$ and $y$ bonds join cells displaced by $\mathbf{a}_1$ and $\mathbf{a}_2$ (Fig.~1a of the main text and Fig~\ref{figS1}a).

\paragraph{Bonds.} Each spin has four bonds, so each site owns six (Fig~\ref{figS1}a). Two lie inside the site, $A_s$--$B_s$ and $B_s$--$C_s$. The other four join the site to its neighbors $s+x$ and $s+y$: $C_s$ to $A_{s+x}$ and $B_{s+x}$, and $A_s$ to $B_{s+y}$ and $C_{s+y}$. Every triangle therefore contains one bond inside a site and two bonds between sites. The up triangles are $\{C_s,A_{s+x},B_{s+x}\}$, and the down triangles are $\{A_s,B_{s+y},C_{s+y}\}$. A bond inside a site is carried by the physical index of one tensor, while a bond between sites is also carried by a virtual bond of dimension $D$. The ansatz thus treats the two kinds of bond differently, although the lattice does not. This is the origin of the small difference between bonds inside and between sites noted in the main text.

\paragraph{Hamiltonian.} Let $h_s=J(\mathbf{S}_{A_s}\cdot\mathbf{S}_{B_s}+\mathbf{S}_{B_s}\cdot\mathbf{S}_{C_s})$ be the couplings inside site $s$. The Trotter gate of the $x$ bond from $s$ to $s+x$ is $e^{-\delta\tau h_b}$, with
\begin{equation}
h_b=J\bigl(\mathbf{S}_{C_s}\cdot\mathbf{S}_{A_{s+x}}+\mathbf{S}_{C_s}\cdot\mathbf{S}_{B_{s+x}}\bigr)+\tfrac14\bigl(h_s+h_{s+x}\bigr).
\label{eq:hb}
\end{equation}
The gate of a $y$ bond is formed in the same way from $\mathbf{S}_{A_s}\cdot\mathbf{S}_{B_{s+y}}$ and $\mathbf{S}_{A_s}\cdot\mathbf{S}_{C_{s+y}}$. Each site belongs to four bonds, so the eight bonds of the $2\times2$ cell contain every coupling of the cell exactly once. The energy is measured term by term: $h_s$ from the one-site reduced density matrices, and the couplings between sites from the two-site ones.

\paragraph{Cell and wavevectors.} The $2\times2$ cell holds four independent tensors, with 12 spins, 24 bonds and eight triangles, four of each orientation. It can hold any order whose period divides $2\mathbf{a}_1$ and $2\mathbf{a}_2$, that is, any order whose wavevectors satisfy $\mathbf{q}\cdot\mathbf{a}_j=\pi n_j$ with integer $n_j$. The spins sit at half-lattice vectors, so the structure factor is periodic in the extended Brillouin zone, which is twice the size of the first. This zone contains 16 such wavevectors, $n_j=0,\dots,3$:
$\Gamma$;
the six M points, the edge centers of the first zone;
six points three quarters of the way from $\Gamma$ to the corners $\mathrm{K}'$ of the extended zone;
and the six M$'$ points, the edge centers of the extended zone, which pair up as $\mathbf{q}$ and $-\mathbf{q}$ and so occupy three grid points (Fig~\ref{figS1}b).
The $120^\circ$ order with $\mathbf{q}=0$ has its Bragg peaks at M$'$. The 12-site valence-bond crystal tied to the singlet monopoles of the Dirac spin liquid has its wavevectors at M~\cite{Song2019}. The cell holds both. Neither the corners K of the first zone nor the corners $\mathrm{K}'$ of the extended zone are on the grid. The cell therefore cannot hold the $\sqrt3\times\sqrt3$ order, which peaks at $\mathrm{K}'$, nor the 36-site valence-bond crystal, whose period is larger still.

\paragraph{Initial state.} Every run starts from the product state in which the spins $A$, $B$ and $C$ of every site point at angles $\theta$, $\theta+120^\circ$ and $\theta+240^\circ$ from the $z$ axis in the $xz$ plane (Fig~\ref{figS1}c). We use $\theta=30^\circ$ without loss of generality. The pattern repeats in every site, so this is the $120^\circ$ state with $\mathbf{q}=0$, with energy $-1/4$ per spin. The offset $\theta$ keeps all eight amplitudes of the site state nonzero. Each site tensor holds this state at virtual index value 0 on all four bonds, plus $10^{-2}$ times a number drawn uniformly from $[0,1)$ on every entry, and is then normalized. The random generator starts from the same seed in every run, and the noise is positive. All tensors stay real. Since $S^y$ is an imaginary matrix, $\langle S^y_j\rangle$ then vanishes identically, and the moments stay in the $xz$ plane. 

\section{Traditional \lowercase{i}PEPS tensor contractions}\label{traditional_ipeps}
\paragraph{Traditional CTMRG.} The environment of each site consists of four corner tensors $C$, of size $\chi^2$, and four edge tensors $T$, of size $\chi^2 D^2$. A directional move absorbs one column or row of the lattice into the environment and truncates the enlarged bonds back to $\chi$ with projectors $P$. A quarter tensor $Q$ is a corner, two edge tensors and a double-layer site tensor $a$ contracted together, resulting in a $\chi^2 D^4$-dimensional matrix where, in our treatment, $\chi\ge D^2$. The projectors $P$ come from a rank-$\chi$ singular value decomposition (SVD) of the product of two quarters, $Q$. Each move ends with a new edge tensor, $T'=PTaP$ (Fig.~\ref{fig1}b, CTMRG), and two new corners. Each corner absorbs the edge tensor next to it in the absorbed column or row and is truncated by one projector, $C'=CTP$. We compute $P$ with a randomized SVD~\cite{Halko2011} which starts in every move from $C$, $T$ and $a$. 
Before the first move, each corner is the double-layer tensor $a$ with the ket and bra legs of its two outward bonds joined, and each edge tensor is $a$ with the ket and bra legs of its one outward bond joined. A CTMRG sweep absorbs every column of the unit cell into the left and right environments, and every row into the upper and lower ones.

\paragraph{Traditional Full Update.} After the CTMRG loop, the site tensor $A$ is updated by the imaginary-time evolution $e^{-\tau H}$ using the given Hamiltonian $H$. The update happens in Trotter steps of size $\delta\tau$. Each step applies to a bond $b$ connecting two neighboring sites with the two-site Trotter gate $g_b=e^{-\delta\tau h_b}$, where $h_b$ is the local two-site Hamiltonian. To apply $g_b$, a QR decomposition first splits each of the two site tensors of the bond as $A=XR$ (Fig.~\ref{fig1}b, tensor update). The reduced tensor $R$ carries the physical index, the shared bond and a third index, of dimension $dD$, that connects it to $X$. The core $X$ carries the other three virtual indices. The norm tensor $N$ is the contraction of the four corner tensors and six edge tensors that surround the two sites with the two cores $X$ and their conjugates. Its four open indices are those that connect the cores to the reduced tensors, in the ket and in the bra layer, so $N$ is a $(dD)^2\times(dD)^2$ matrix. The new reduced tensors $R_1'$ and $R_2'$, which keep bond dimension $D$, minimize $\|R_1'R_2'-g_bR_1R_2\|_N^2$, the squared distance measured with $N$ as the metric. Before the minimization, $N$ is made positive definite and the bond gauge is fixed. The minimization alternates between $R_1'$ and $R_2'$, and each half-step is a linear solve (ALS: alternating least squares). The new site tensors are $A'=XR'$. Two directional CTMRG moves across the bond then absorb them into the environment following the fast full update algorithm~\cite{Phien2015}.

\paragraph{Traditional Observable Calculation.} Once the converged iPEPS tensors are obtained, local observables are efficiently calculated
by constructing reduced density matrices from the converged tensors. The magnetic moment $m$ is calculated from the one-site reduced density matrices $\rho_i$. Likewise, the energy $E$ is comprised of two-site terms calculated from reduced density matrices $\rho_b$ (Fig.~\ref{fig1}b, measurement).

\section{Slicing and sharding}
\label{sm:slicing}
\begin{figure*}[h]
\includegraphics[width=\textwidth]{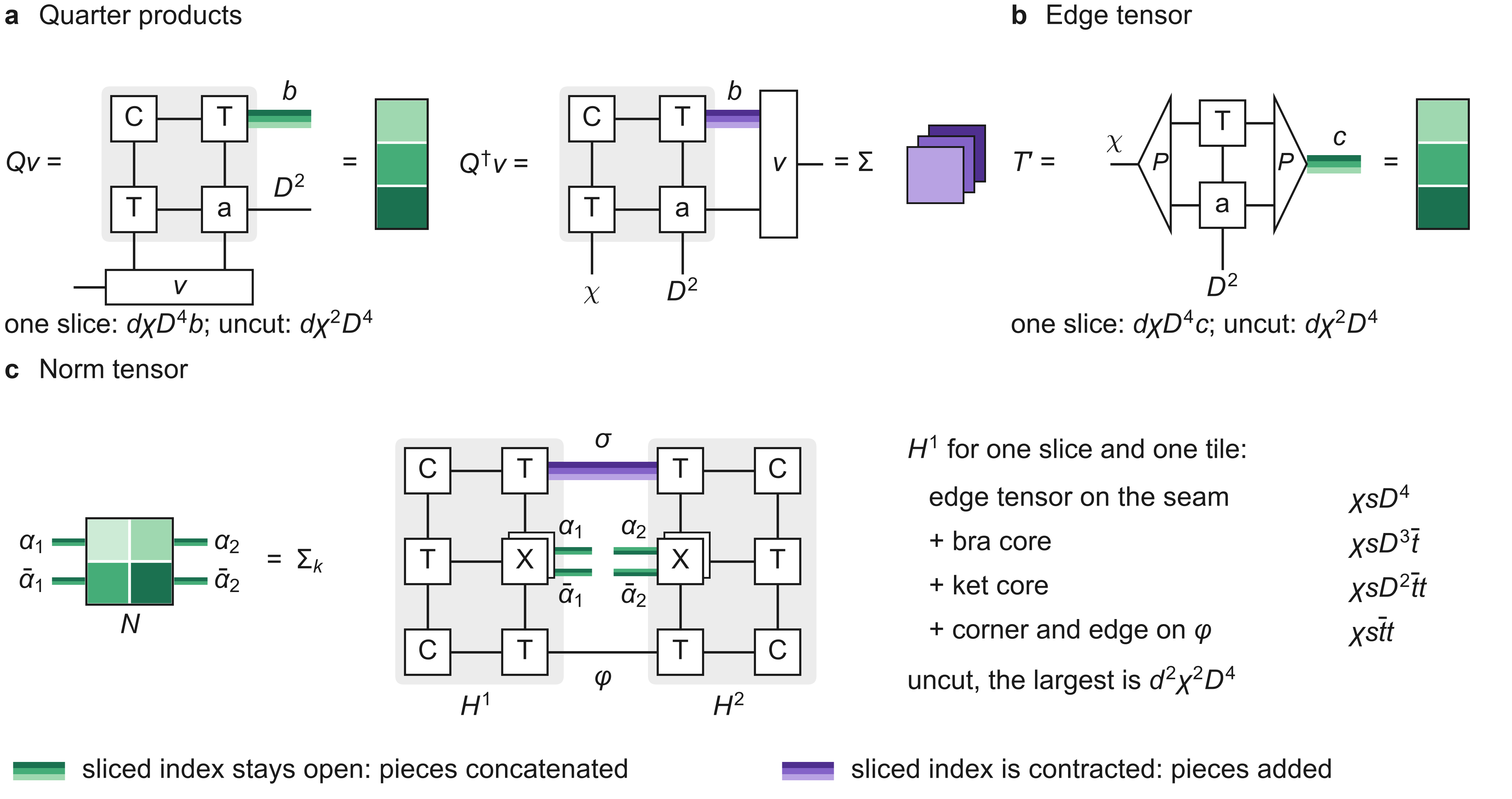}
\caption{Contractions cut into slices or tiles, expanding on Fig.~1b of the main text. Boxes are tensors and lines are bonds; a striped bond is an index cut into slices, which are concatenated if the index stays open (green) and added if it is summed (purple). Sizes are numbers of entries of the largest intermediate; $d=8$ is the physical dimension of a site.
\textbf{a}~Products of the quarter $Q$ (gray) with a block of vectors $v$, as the randomized SVD uses them. In $Qv$ the open $\chi$ leg of $Q$ is cut into slices of $b$ values, which give slabs of the result. In $Q^\dagger v$ the same leg is summed, and each slice gives a full-size partial result.
\textbf{b}~The edge tensor $T'=PTaP$, cut along its new $\chi$ leg into slices of $c$ values.
\textbf{c}~The norm tensor $N$ as a sum over the slices $\mathcal S_k$ of the seam $\sigma$, Eq.~(\ref{eq:Ncut}). The halves $H^1$ and $H^2$ (gray) each contain the core $X$ of their site and its conjugate (behind), and are joined by $\sigma$ and by the second bond $\varphi$. The open legs, $\alpha_j$ in the ket and $\bar\alpha_j$ in the bra, are cut into tiles of $t$ and $\bar t$ values. Right: the entries left after each contraction that builds $H^1$ for one slice and one tile, the terms of Eq.~(\ref{eq:Mplan}).}
\label{figS2}
\end{figure*}

In Fig.~\ref{figS2}, we show the details of  contractions we slice, expanding on Fig.~1b of the main text. Across GPUs, pieces that are concatenated are gathered and pieces that are added are summed, onto every GPU in CTMRG and onto one GPU for $N$. With $\chi=D^2$, the largest intermediate grows as $D^8$ uncut and as $D^6$ when $b=c=1$. In fully-converged simulations, a slice of a quarter product holds $b=D$ values of its index below $D=18$ and $b=1$ from $D=18$, where wider slices ran out of memory. The slices of $T'$ have their own width $c$, the largest that keeps one slice below 12~GiB: $c=D$ up to $D=14$, and $c=12$, 5, 3 and 1 at $D=16$, 18, 20 and 22.

\paragraph{Norm build.} Let $n=dD$. The four open legs of $N$, $\alpha_1,\bar\alpha_1$ and $\alpha_2,\bar\alpha_2$, connect the ket and bra cores of sites 1 and 2 to their reduced tensors. The network splits into a half $H^1$ around site 1 and a half $H^2$ around site 2, joined by two $\chi$ bonds, the seam $\sigma$ and a second bond $\varphi$:
\begin{equation}
N_{\alpha_1\alpha_2,\bar\alpha_1\bar\alpha_2}=\sum_{\sigma,\varphi=1}^{\chi}H^1_{\sigma\varphi\alpha_1\bar\alpha_1}\,H^2_{\sigma\varphi\alpha_2\bar\alpha_2}.
\label{eq:Nhalves}
\end{equation}
We cut $\sigma$ into slices $\mathcal S_k$ of $s$ values, and the ket and bra legs into tiles of $t$ and $\bar t$ values. A tile $(I_1,I_2)$ of $N$, with $I_j$ a range of $(\alpha_j,\bar\alpha_j)$, is then
\begin{equation}
N_{I_1I_2}=\sum_{k=1}^{\chi/s}\,\sum_{\sigma\in\mathcal S_k}\sum_{\varphi=1}^{\chi}H^1_{\sigma\varphi I_1}\,H^2_{\sigma\varphi I_2},
\label{eq:Ncut}
\end{equation}
so slices are added and tiles concatenated.

For one slice and one tile, the contractions that build $H^1$ leave in turn $\chi sD^4$, $\chi sD^3\bar t$, $\chi sD^2\bar tt$ and $\chi s\bar tt$ entries, after absorbing the edge tensor on the seam, the bra core, the ket core and the rest; $H^2$ is built in the same way. The planner estimates the peak memory of a plan as
\begin{equation}
\mathcal M=\text{margin}\times\rho\,w\,\bigl(\chi sD^4+\chi sD^3\bar t+\chi sD^2\bar tt+n^4\bigr),
\label{eq:Mplan}
\end{equation}
where $w$ is the size of one entry in bytes. The bracket counts the entries of the intermediates and of $N$ itself, $n^4$. The leanest plan, $s=1$ and $\bar t=t=n/2$, divides the largest term, $d^2\chi^2D^4$ uncut, by $4\chi$. A build takes more memory than $w$ times the bracket, because the input tensors stay in memory and each contraction makes working copies of its tensors. The factor $\rho$ is the ratio of the two: the peak memory that tensors occupy during a test build, divided by $w$ times the bracket. The planner uses one value of $\rho$ for every plan and every $D$. The margin keeps the estimate above the memory that a build takes from the GPU when this one value falls short. This value can fall short for two reasons. First, the working copies differ from plan to plan, and so does $\rho$. Second, PyTorch's allocator takes memory from the GPU in blocks and keeps freed blocks for reuse, so it holds more memory than the tensors occupy. An estimate that is too high only rules out faster plans, while one that is too low lets a build run out of memory.

Our runs used double precision, so $w=8$~bytes, and set $\rho=3.3$ and the margin to 1.2. The estimate is then 4.0 times $w$ times the bracket. In 73 test builds on one GPU, from $D=8$ to 24, $\rho$ was 2.0 to 2.9, and the memory that the allocator held reached 3.7 times $w$ times the bracket. The estimate stayed above this memory in every build. Without the margin, it would have fallen below in 24 of them.

Cutting does not change the work of building one half, $W_{1/2}\approx\chi^2D^4n^2+\chi^3D^2n^2=2d^2D^{10}$ multiply--adds at $\chi=D^2$. It changes how often each half is built: the tiles of $H^2$ are either kept, at $\chi sn^2$ entries per slice, or rebuilt for every tile of $H^1$. Hence
\begin{equation}
W\approx(1+\nu)\,W_{1/2}+\chi^2n^4,\qquad
\nu=\begin{cases}1 & \text{if the tiles of } H^2 \text{ are kept},\\ (n/t)(n/\bar t) & \text{otherwise},\end{cases}
\label{eq:Wplan}
\end{equation}
where $\chi^2n^4$ joins the halves. Slicing adds no work, and its $\chi/s$ pieces cost time only when they are small: at $D=10$ the leanest plan takes 0.37~s, against 0.27~s uncut. At $D=20$ every build we timed runs at 28--33~TFLOP/s per GPU, counting a multiply--add as two operations, so its time follows $W$.

\paragraph{Planner.} A planner chooses $s$, $t$ and $\bar t$. Its candidates depend only on $\chi$, $D$ and $n$: slices with $s=\chi/2$, $D$, 2 or 1; tiles of $n/2$ on the bra legs, the ket legs or all four; combinations of both; and the uncut build. It keeps those with $\mathcal M\le f\mathcal M_{\rm free}$, where $\mathcal M_{\rm free}$ is the free memory plus the memory that the allocator holds but does not use, on the GPU with the least; $f=0.5$ in the runs up to $D=20$. At the first build, it times each remaining candidate once, on the slowest GPU, and keeps the fastest. At $D=20$, Eq.~(\ref{eq:Mplan}) gives 63~GB for $s=1$ with $\bar t=t=n/2$, 96~GB for $s=1$ with $\bar t=n/2$ and $t=n$, and at least 169~GB for every other candidate. With $f=0.5$ only the first fits. No sliced candidate keeps the tiles of $H^2$, so this plan rebuilds $H^2$ for each of its four tiles of $H^1$: $W=2.5W_0$, where $W_0=2.9\times10^{15}$ is the uncut work, and a build took 30~s on 16 GPUs. With $f=0.8$ the second plan also fits, with $W=1.5W_0$, and a build took 16~s. Fig.~2d of the main text times the first plan with the tiles of $H^2$ kept, $W=1.03W_0$, in 13~s. Keeping them makes this plan 2.0--2.5 times faster from $D=8$ to 24, with no measurable change in peak memory.

\paragraph{Exactness.} Cutting a contraction changes only the order in which floating-point numbers are added. Where the uncut norm build fits, the cut build agrees with it to a relative $4\times10^{-15}$. The sharded measurement reproduces the serial one to $2\times10^{-16}$ at $D=16$, and the sharded CTMRG reproduces the single-GPU one to $2\times10^{-16}$ on test states (Sec.~\ref{sm:sq}). Over many steps the differences grow, but they stay at the level of other rounding errors. At $D=14$, 100 steps from the same state on 8 and on 16 GPUs give energies that differ by $6\times10^{-8}$ per spin and moments that differ by $2\times10^{-8}$. One renormalization of 40 sweeps moves the energy four times as much, by $3\times10^{-7}$ per spin. Sec.~\ref{sm:runs} compares two complete runs at $D=8$.

\paragraph{Time per step.} In Table~\ref{tab:split}, we split one full-update step into its parts. Half of the step at $D=20$ goes to CTMRG. In a sweep of eight moves, about 185~s on 16 GPUs, rebuilding the slices of the quarters takes 86\% of the time. The randomized SVD applies each quarter seven times per projector, six times to a block of vectors and once more to assemble the projector, and each application rebuilds the slices. The products of the slices with the vectors take 5\%, the rest of the move 7\%, the QR and SVD that every GPU repeats 1\%, and the collectives less than 1\%.

\begin{table}[t]
\caption{Time of one full-update step and its parts, in seconds. CTMRG: the two directional moves after each of the eight bond updates. One GPU: the positive approximation, gauge fixing and ALS, which run on the GPU that holds $N$.}
\label{tab:split}
\begin{ruledtabular}
\begin{tabular}{lrrr}
 & $D=14$, 8 GPUs & $D=14$, 16 GPUs & $D=20$, 16 GPUs\\
\hline
Step & 61.5 & 44.7 & 742\\
CTMRG & 26.6 & 14.3 & 364\\
Norm builds & 9.6 & 5.1 & 237\\
One GPU & 25.3 & 25.3 & 141\\
\quad eigendecompositions & 20.5 & 20.6 & 124\\
\end{tabular}
\end{ruledtabular}
\end{table}

The positive approximation, gauge fixing and ALS take 141~s per step at $D=20$, while the other GPUs wait. Most of this time goes to 16 eigendecompositions of the $25\,600\times25\,600$ matrix $N$, two per bond, because the positive approximation shifts every $N$ once. At $D=14$ it takes 25~s on 8 GPUs and on 16, while the CTMRG and the norm build run 1.9 times faster on 16. It then makes up 57\% of the step.

\paragraph{Measurement.} The density matrix of a bond is built from two halves of the network, each cut into eight blocks. It keeps the eight blocks of one half in memory only if they fit in a quarter of the free GPU memory. Otherwise it recomputes both halves for every pair of blocks, 128 half-contractions instead of 16. At $D=20$ the eight blocks need 33~GB, so 131~GB must be free.

\section{Simulation parameters and fully-converged runs}
\label{sm:runs}

All benchmarks and fully-converged runs were performed on NVIDIA GB200 GPUs. Table~\ref{tab:settings} lists the settings shared by all runs, and Table~\ref{tab:runs} details the fully-converged runs. Every run opens with ten Trotter steps at $\delta\tau=0.1$, which take it to $\tau=1$. It continues at $\delta\tau=0.01$ in blocks of 100 steps, so that each block advances $\tau$ by 1. A block begins and ends with a CTMRG renormalization of 40 sweeps. Within a block, the fast full update refreshes the environment with two directional moves after each bond update (Sec.~II of the main text). The energy and the moments are measured at the end of every block, in the environment of its closing renormalization. The runs stop at $\tau=40$. The runs at $D=10$, 12, 14, 16, 18 and 20 were continued to $\tau=50$ with the same settings.

All calculations ran on NVIDIA GB200 NVL72 systems in two clusters with the same node hardware. Each node holds two NVIDIA Grace CPUs (72 Arm Neoverse V2 cores each) and four NVIDIA Blackwell GPUs with 185~GiB of memory each. GPUs in one rack are connected by NVLink, and nodes in different racks communicate over four 400~Gb/s InfiniBand links per node. Both clusters ran the same container image, built on the NVIDIA PyTorch container 26.06 and our extended version of Ace-TN 0.1.3.

\begin{table}[h]
\caption{Settings shared by all runs.}
\label{tab:settings}
\begin{ruledtabular}
\begin{tabular}{ll}
Arithmetic & double precision, real tensors\\
Unit cell & $2\times2$ sites, four independent tensors\\
Environment & $\chi=D^2$\\
Initial state & $120^\circ$ product state with $\mathbf{q}=0$, plus noise (Sec.~\ref{sm:lattice})\\
Trotter steps & 10 at $\delta\tau=0.1$, then $\delta\tau=0.01$\\
Block & 100 steps (25 at $D=14$ and 16; 10 at $D=3$--6)\\
Renormalization & 40 CTMRG sweeps before and after each block\\
Projectors & half-system, from a rank-$\chi$ randomized SVD with two\\
 & oversampling vectors and two power iterations\\
Norm tensor & identity added until all eigenvalues exceed $10^{-12}$;\\
 & gauge fixed as in Ref.~\cite{Phien2015}\\
Bond update & ALS, stopped when the cost changes by\\
 & less than $10^{-15}$ (relative) or after 100 iterations\\
Measurement & at the end of every block\\
\end{tabular}
\end{ruledtabular}
\end{table}

\begin{table}[t]
\caption{Fully-converged runs on NVIDIA GB200 GPUs. The time per full-update step excludes renormalizations and measurements. It is the median over blocks; at $D=20$ and 22 it comes from timed blocks. The runs at $D=3$--6 used one GPU each.}
\label{tab:runs}
\begin{ruledtabular}
\begin{tabular}{rrrr}
$D$ & GPUs & Final $\tau$ & Time per step (s)\\
\hline
7 & 8 & 40 & 1.75\\
8 & 8 & 40 & 2.59\\
9 & 8 & 40 & 3.99\\
10 & 8 & 50 & 6.05\\
11 & 8 & 40 & 10.8\\
12 & 8 & 50 & 18.7\\
13 & 8 & 40 & 35.2\\
14 & 8 & 50 & 93.5\\
16 & 16 & 50 & 172\\
18 & 16 & 50 & 251\\
20 & 16 & 50 & 743\\
22 & 64 & 50 & 359\\
\end{tabular}
\end{ruledtabular}
\end{table}

\section{Bond energies}
\label{sm:bonds}
\begin{figure*}[h]
\includegraphics[width=\textwidth]{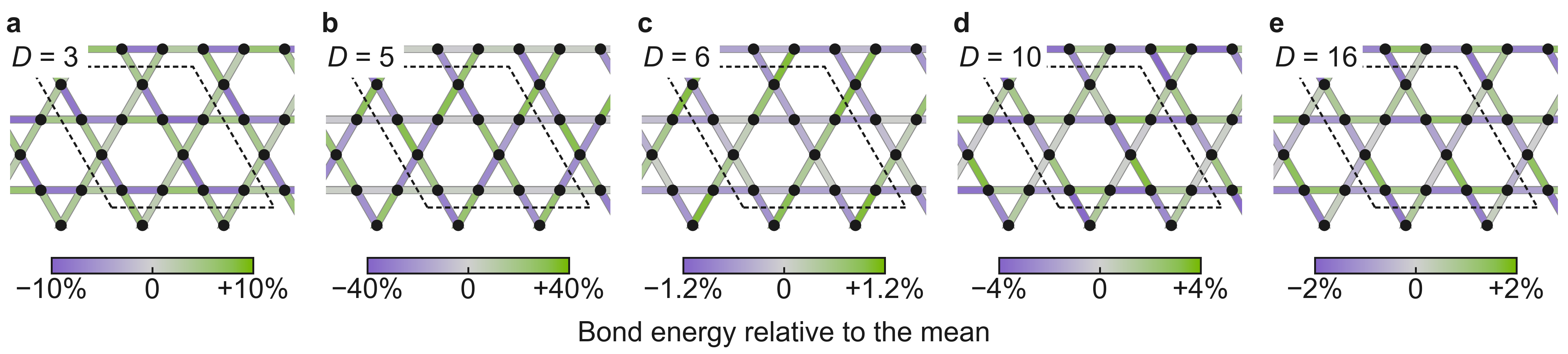}
\caption{Bond energies $\langle\mathbf{S}_i\cdot\mathbf{S}_j\rangle$ at (a)~$D=3$, (b)~$D=5$, (c)~$D=6$, (d)~$D=10$ and (e)~$D=16$. Each bond is colored by its energy relative to the mean of the 24 bonds of the cell.}
\label{figS3}
\end{figure*}

In Fig.~\ref{figS3}, we show the bond energies of the states with $D=3$, 5 6, 10 and 16 as in Fig.~3c of the main text shows them for $D=20$. While the average bond energy within the unit cell remain constant, there is still a site-to-site variation. This site to site variations lead to different patters, particularly at small $D$ where classical order is melting as quantum fluctuations take over. For instance, at $D=5$, the variation in bond energy develops a stripe pattern which is dissolved at $D=6$. As spin liquid becomes dominant at $D=10$, the pattern is fixed and the variation in bond energy becomes smaller as $D$ increases.

None of the three states has a pattern with the period of the cell. We measure such a pattern by its amplitude at the three M points, $|\frac14\sum_s\eta_se_b(s)|$, where $e_b(s)$ is the energy of bond $b$ in site $s$ of the cell and $\eta_s=\pm1$ are the phases of the M point, and in the same way for the energies of the triangles. The largest amplitude per bond is $1.4\times10^{-3}$, $1.5\times10^{-3}$ and $8.5\times10^{-4}$ at $D=9$, 10 and 16. It leaves the triangles unchanged: their largest amplitude stays below $10^{-4}$, and all eight triangles of the cell agree to 0.03\%. A crystal of singlets would instead modulate bonds and triangles alike, by 0.19--0.38. Over all states with $D\ge6$, the largest amplitude per bond is $2.2\times10^{-3}$, at $D=13$.

The pattern that the maps do show repeats in every site, so it has no wavevector. It follows the grouping of the spins into sites. The bonds inside a site are the weakest: at $D=9$, 10 and 16 they are 1.0\%, 2.9\% and 1.6\% weaker than the bonds between sites, against 0.2\% at $D=20$. The bonds between sites that end on a $B$ spin, the middle spin of each site, are the strongest. Every triangle contains one bond of each kind, plus one $A$--$C$ bond (Fig.~\ref{figS1}a), so this bias moves energy within a triangle but not between triangles. It does make the three directions of bonds differ: the $A$--$C$ bonds, which never lie inside a site, are 0.8\%, 1.0\% and 0.15\% weaker than the other two directions, and 0.07\% at $D=20$. Of the states shown, both biases are largest at $D=10$ and smallest at $D=20$.

\section{Structure factor}
\label{sm:sq}

We write $S^{aa}(\mathbf{q})$ for the part of Eq.~(\ref{eq:sq}) of the main text that comes from spin component $a$, so that $S=\sum_aS^{aa}$ and $S_\parallel=S^{xx}+S^{zz}$. For $\mathbf{q}$ on the grid of Sec.~\ref{sm:lattice}, the phase $\eta_s=e^{i\mathbf{q}\cdot\mathbf{R}_s}$ of every site is $\pm1$, and only four patterns of phases occur in the cell. For each pattern, each component $a$ and each spin $\nu$ of a site, we insert the operator $e^{\epsilon\eta_sS^a_{s\nu}}$ between the ket and bra layers of every site $s$. This amounts to replacing each site tensor $A_s$ by $e^{\epsilon\eta_sS^a_\nu/2}A_s$. Every spin operator $S^a_j$ commutes with the inserted operators, so
\begin{equation}
\frac{d\langle S^a_j\rangle_\epsilon}{d\epsilon}\Big|_{\epsilon=0}=\sum_s\eta_s\bigl(\langle S^a_jS^a_{s\nu}\rangle-\langle S^a_j\rangle\langle S^a_{s\nu}\rangle\bigr),
\label{eq:smderiv}
\end{equation}
where the sum runs over all sites of the infinite lattice~\cite{Ponsioen2023}. With $M^a_{\mu\nu}=\frac14\sum_s\eta_s\,d\langle S^a_{s\mu}\rangle_\epsilon/d\epsilon$, summed over the four sites of the cell, the structure factor is
\begin{equation}
S^{aa}(\mathbf{q})=\frac13\sum_{\mu,\nu}e^{i\mathbf{q}\cdot(\mathbf{r}_\nu-\mathbf{r}_\mu)}M^a_{\mu\nu}.
\label{eq:smsq}
\end{equation}
Each pattern of phases is shared by four wavevectors, which the phases $e^{i\mathbf{q}\cdot\mathbf{r}_\nu}$ of the three spins of a site tell apart. This gives the 16 wavevectors of Sec.~\ref{sm:lattice}.

\paragraph{Numerical derivative.} Starting from the converged environment of the final tensors, we insert the operators, run 40 CTMRG sweeps with the settings of fully-converged runs, and measure $\langle S^a_j\rangle_\epsilon$ on all 12 spins. Rerunning CTMRG lets its projectors respond to the insertion. Such sums then converge at much smaller $\chi$ than in an environment held fixed~\cite{Ponsioen2023}. The randomized SVD draws its random sketch anew from a fixed seed before every sweep, so the runs at $+\epsilon$ and $-\epsilon$ share their sketches. We take central differences $\Delta(\epsilon)$ at $\epsilon=5\times10^{-3}$ and $10^{-2}$ and combine them by Richardson extrapolation, $[4\Delta(\epsilon)-\Delta(2\epsilon)]/3$. For $a=y$, the inserted operator is complex, and so are the tensors. Since $\langle S^y_j\rangle_\epsilon$ is odd in $\epsilon$, runs at $+\epsilon$ suffice.

\paragraph{Checks.} On plaquette states and on decoupled chains, whose sums follow exactly from their transfer matrices, the procedure reproduces the exact values to about $10^{-11}$. On our states, $M^a_{\mu\nu}$ must be symmetric. It is, to $5.6\times10^{-4}$ at $D=7$ and $1.2\times10^{-4}$ at $D=12$, and drawing the sketches from another seed changes its entries by at most $3.6\times10^{-4}$ and $8.1\times10^{-5}$. All its eigenvalues are positive, as they must be for a sum of fluctuations.

\paragraph{Large $D$.} At $D=18$ and 20, we computed $S_{||}$, at $\Gamma$ and M$'$. Instead of one spin at a time, we inserted $e^{\epsilon\eta_s(S^a_{sA}+S^a_{sB}+S^a_{sC})}$, which gives the sum over $\nu$ in Eq.~(\ref{eq:smderiv}) directly. At $\Gamma$, where all phases are 1, the derivative of the total moment of the cell then gives $S^{aa}(\Gamma)$ from a single set of runs, at the cost of the symmetry check above. These runs use the sliced and sharded CTMRG of Sec.~II~B of the main text on 16 GPUs. A sweep at $D=20$ takes 193~s there, instead of about 2900~s on one GPU. On test states, the runs on 16 GPUs and on one agree to $2\times10^{-16}$. At $D=16$, this variant gives $S_\parallel(\Gamma)=0.002937$, 0.5\% above the 0.002924 obtained one spin at a time; the difference is within the scatter between successive sweeps. At $D=20$, $S_\parallel(\Gamma)=0.002394$ after 40 sweeps and 0.002417 averaged over the last ten, which scatter by $3.4\times10^{-5}$. Figure~3h of the main text uses the value after 40 sweeps, as at smaller $D$.

\end{document}